\documentclass[conference,9pt]{IEEEtran}
\IEEEoverridecommandlockouts
\usepackage{cite}
\usepackage{amsmath,amssymb,amsfonts}
\usepackage{algorithmic}
\usepackage{graphicx}
\usepackage{textcomp}
\usepackage{xcolor}
\usepackage{bm}
\usepackage{siunitx}
\robustify\bfseries
\usepackage{booktabs}
\usepackage{multirow}
\usepackage{makecell}
\usepackage[hidelinks]{hyperref}
\usepackage{pifont}
\usepackage{threeparttable}
\usepackage[capitalize,nameinlink]{cleveref}
\usepackage[ruled,vlined,linesnumbered]{algorithm2e}
\usepackage{listings}
\usepackage{xcolor}
\usepackage{microtype}
\crefname{equation}{}{}
\Crefname{equation}{Equation}{Equations}

\usepackage{pifont}% http://ctan.org/pkg/pifont

\def\e{\ensuremath{\mathbf{e}}}

\def\x{\ensuremath{\mathbf{x}}}

\newcommand\blfootnote[1]{%
  \begingroup
  \renewcommand\thefootnote{}\footnote{#1}%
  \addtocounter{footnote}{-1}%
  \endgroup
}

\def\BibTeX{{\rm B\kern-.05em{\sc i\kern-.025em b}\kern-.08em
    T\kern-.1667em\lower.7ex\hbox{E}\kern-.125emX}}
\begin{document}

\title{Better Data Is the Key to Winning the Real-TSE Challenge}

\author{%
\IEEEauthorblockN{Dominik Klement$^{*1,2}$, Yoshiki Masuyama$^1$, Christoph Boeddeker$^1$, \\Kohei Saijo$^{3}$, Julius Richter$^1$, Gordon Wichern$^1$, Jonathan Le Roux$^1$}
\IEEEauthorblockA{$^1$Mitsubishi Electric Research Laboratories, Cambridge, USA, \\ $^2$Speech@FIT, Brno University of Technology, Czechia, $^3$Mitsubishi Electric Corporation, Kanagawa, Japan
}}

\maketitle

\begin{abstract}
This work presents our submission to the Real-TSE challenge. To push the target speaker extraction (TSE) performance on far-field conversational recordings, we focus on curriculum training and data pre-processing rather than model architecture tuning. 
Starting from fully-overlapped synthetic mixtures, we progressively adapt the model to simulated conversations, simulated far-field mixtures created from real single-talker segments, and finally real far-field mixtures using synchronized and enhanced close-talk pseudo-targets.
Our results show strong performance on the Real-T DEV data, which was confirmed by our system achieving first place in Track 2. 
Finally, we analyze metric robustness and show that two of the four evaluation metrics can be substantially inflated by adversarial optimization while leaving the remaining metrics nearly unchanged.

\end{abstract}


\section{Introduction}

\blfootnote{$^*$Work done while Dominik Klement was an intern at MERL.}

\vspace{-5pt}
Target speaker extraction (TSE) aims to extract a speaker of interest from a speech mixture, potentially corrupted by noise or reverberation.
Existing methods are typically trained and evaluated on simulated datasets, such as Libri2Mix~\cite{cosentino2020librimix}, where they improve SI-SDR~\cite{leroux2019sdr} by over 20 dB~\cite{zeng2025usef}.
However, these models often fail to generalize to real-world recordings, e.g., CHiME-6~\cite{watanabe2020chime6} or DipCo~\cite{vansegbroeck2020dipco}, due to mismatches in overlapping patterns and acoustic conditions.

To address this, the Real-T dataset~\cite{li2025realt} was introduced as a challenging development and evaluation benchmark comprising both English and Chinese recordings. The dataset is based on post-processed noisy and reverberant conversational speech mixtures up to one minute long with multiple overlapping speakers.

In this work, we present our submission to the Real-TSE Challenge%
\footnote{\url{https://real-tse.github.io/challenge/}}%
. 
Rather than developing new TSE architectures, we base our system on the baseline Band-split RNN (BSRNN) model architecture~\cite{zhang2025multi} and focus on data pre-processing and curriculum training with real far-field conversational mixtures. By doing so, we demonstrate that strong performance and model robustness can also be achieved with a relatively simple model by reducing the domain mismatch through carefully-designed data and training pipeline. The data preparation and training code base is available on GitHub~\footnote{\url{https://github.com/merlresearch/real-tse-training}}.

\section{Data Processing}
\begin{figure}[t!]
\centering
\includegraphics[width=\columnwidth]{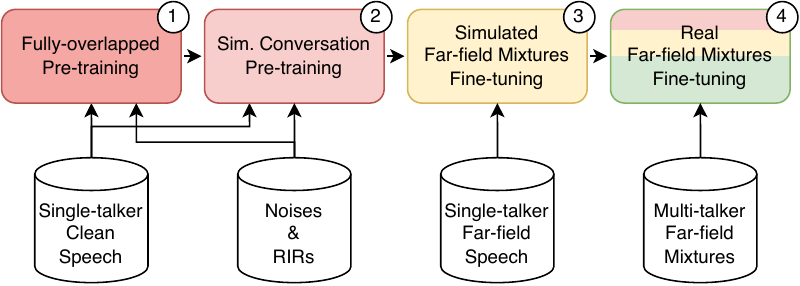}
\caption{
Training and data pipeline overview. Stages 1 and 2 use artificial mixtures created from clean speech, additive noise, and real or simulated RIRs. Stage 3 utilizes artificial mixtures created from single-talker segments from far-field noisy recordings. Stage 4 utilizes real far-field noisy mixtures and data from stages 2 and 3.
}
\label{fig:overview}
\vskip -3mm
\end{figure}

In this section, we describe our multi-stage data processing pipeline, which cleans large-scale single-speaker recordings for simulated pre-training and constructs pseudo-targets for real recordings from far-field and close-talk recordings as shown in \cref{fig:overview}.

\subsection{Pre-training Speech Data Processing}
For the first and second training stages in \cref{fig:overview}, we constructed a large-scale clean speech dataset by combining multiple open datasets containing many speakers and broad speaking style variability: LibriSpeech~\cite{panayotov2015librispeech}, VoxCeleb2~\cite{chung2018voxceleb2}, Emilia-YODAS English and Chinese~\cite{he2025emilia}, VCTK~\cite{yamagishi2019vctk}, and EARS~\cite{richter2024ears}. 

First, we used DNSMOS OVRL~\cite{reddy2021dnsmos} to only keep the recordings with score above $3.0$.
Then, we applied the ClearerVoice~\cite{zhao2025clearervoice} MOSSFormer~\cite{zhao2023mossformer} mask-based speech enhancement to pre-process the noisy corpora such as VoxCeleb2 and Emilia-YODAS. Then, we computed speaker cosine similarity between the original and the enhanced recordings using a pre-trained ResNet34 model from WeSpeaker~\cite{wang2023wespeaker} to further filter out data with speaker similarity lower than $0.85$. We observed that the outliers with low speaker similarity contained multiple speakers or severe degradation that is difficult to clean up.

Afterwards, we computed word-level alignments using Montreal Forced Aligner (MFA)~\cite{mcauliffe2017mfa} to avoid sampling non-speech segments as enrollments or targets.

\subsection{Noises and Room Impulse Responses}
To improve the system robustness to real-world acoustic conditions, we applied room impulse responses (RIRs) on a clean input mixture and enrollment independently with a probability of 0.8. The RIRs were randomly sampled from DNS4~\cite{dubey2022dnschallenge} and from synthetic impulse responses simulated using Pyroomacoustics~\cite{scheibler2018pyroomacoustics} with weights 0.8 and 0.2, respectively. We purposely simulated larger rooms to cover the scenarios of longer echoes by randomly selecting the width and the depth between $10$ and $20$ meters with ceiling height sampled randomly between $3$ and $7$ meters.

Furthermore, to increase the robustness against multiple noises, we used the following noise databases containing stationary and impulsive noises: CHiME-3~\cite{barker2015chime3}, DEMAND~\cite{thiemann2013demand}, DNS4~\cite{dubey2022dnschallenge}, FMA~\cite{defferrard2017fma}, FSD50K~\cite{fonseca2022fsd50k}, MUSAN~\cite{snyder2015musan}, WHAM!~\cite{Wichern2019-gp}, and simulated wind noises from the URGENT challenge~\cite{saijo2025urgent}.

To increase the probability of the stationary-like ambient noises, we used weighted sampling with the probability of sampling CHiME-3, WHAM!, and wind noises set to $0.15$, and the probability of all the other noises set to 0.11. Signal-to-noise ratio (SNR) was randomly sampled from $[-5, 15]$~dB range and the noise was independently sampled and added to the input mixture and the enrollment with probability $0.8$. Therefore, all combinations of clean and noisy mixture and enrollment pairs were covered during training.

\subsection{Real Data Processing}
While noisy and reverberant synthetic mixtures provide a solid starting point, they do not resemble natural conversations between people. To increase the training data difficulty and present such data during training, we included the following real-world conversational datasets: CHiME-6~\cite{watanabe2020chime6}, AMI~\cite{carletta2005ami}, AISHELL-4~\cite{fu2021aishell4}, and AISHELL-5~\cite{dai2025aishell5}. As shown in \cref{fig:overview}, we utilized these data during the last two stages of our pipeline, where we first used single-talker segments for creating far-field mixtures. Then, multi-talker far-field segments were used to improve the model performance further. Data processing for each stage is separately described below.

% \subsubsection*{Single-talker Far-field Mixtures}
\noindent\textbf{Single-talker Far-field Mixtures:}
First, we selected single-talker speech segments based on the provided dataset annotations. For AISHELL-4, which does not contain close-talk recordings, we performed GSS~\cite{boeddecker2018gss} on multi-channel audio using ground-truth speaker diarization and applied ClearerVoice speech enhancement afterwards. For the rest, we cut out the same segments from the speaker's close-talk microphone and averaged all the close-talk channels if multiple were available. Then, we applied ClearerVoice speech enhancement to denoise and dereverberate the close talk recordings.

To enable training on far-field recordings with close-talk targets, we performed max-peak cross-correlation synchronization with maximum lag set to one second. 
Afterwards, inspired by~\cite{nakatani2026generating}, we applied a causal Wiener filter with 10~ms window (160 taps) to project the close-talk signal to the corresponding far-field. To ensure that such filter can be estimated, we shifted the close-talk recording by a quarter of the width of the Wiener filter such that the far-field recording preceded the corresponding close-talk recording.
After projecting the close-talk recording to the corresponding far-field recording, we observed noise in the projected signal caused by the fact that the far-field recordings are noisy.
Hence, we applied speech enhancement once more at the very end to clean up the projected close-talk.

To avoid training on corrupted examples, we used Nvidia Parakeet-V2~\cite{sekoyan2025canary} to filter out all the utterances with close-talk WER higher than 30\% on AMI and CHiME-6. We did not perform WER-based filtering on AISHELL datasets, as these are relatively simple and clean datasets compared to CHiME-6 or AMI.

\noindent\textbf{Real Far-field Mixture Training:}
Compared to the single-talker far-field mixtures, close-talk microphones do not only capture the speaker of interest. Instead, they tend to contain significant amount of non-target speech often referred to as cross-talk. To allow training on real mixtures, removing cross-talk is necessary. 

First, we selected multi-talker conversational segments with max duration 30~s with at least 2 active speakers. Then, we found an enrollment for each speaker that is at least 10 seconds long, majority of which is speech. Afterwards, we used the best-performing TSE model trained on the simulated far-field mixtures to reduce cross-talk on CHiME-6 and AMI close-talk microphones. The Parakeet-V2 ASR was then used to filter out segments with WER above 50\% on CHiME-6 and 30\% on AMI, keeping the rest of the close-talk far-field pairs for training. At the end, we performed synchronization and close-to-distant projection as described above, and applied speech enhancement to get rid of the projection noise.

\section{Training Curriculum}
As shown in~\cite{bengio2009curriculum}, multi-stage curriculum pre-training, which begins with easier data and progressively introduces more challenging examples, improves model performance, generalization, and convergence. As shown in~\cref{fig:overview}, we adopted a four-stage training strategy.

% \subsection{Fully-overlapped Pre-training}
\noindent\textbf{Fully-overlapped Pre-training:}
We started with pre-training the TSE model from scratch using fully-overlapped data simulated on-the-fly with randomly-sampled enrollments. This stage was designed to teach the model the mapping between the enrollment and the mixture and to extract the target speaker. The training was performed for 200k training steps.

% \subsection{Noisy Simulated Conversations}
\noindent\textbf{Noisy Simulated Conversations:}
Next, we initialized the model from the previous stage and used on-the-fly generated conversational mixtures simulated by a modified FastMSS~\cite{polok2026mind} simulator for training. This stage encouraged the model to adapt to more natural conversations, including pauses and silence.

% \subsection{Far-field Mixtures}
\noindent\textbf{Simulated Far-field Mixtures:}
After the second pre-training stage, we continued training on on-the-fly simulated far-field mixtures generated from single-talker segments extracted from CHiME-6, AMI, AISHELL-4, and AISHELL-5. To prevent potential device or channel classification, we simulated far-field mixtures using speakers from the same session, device, and channel. Enrollment utterances were randomly sampled from the single-talker segments without any further channel or device constraints. Since AMI does not contain a lot of background noise, we augmented both the mixtures and the enrollment utterances with artificial noise with probability $0.2$.

% \subsection{Real Far-field Mixtures}
\noindent\textbf{Real Far-field Mixtures:}
Lastly, the fourth stage used real noisy mixture training against targets extracted by our previous TSE model. To increase the variability during this training stage, we mixed in 20\% of synthetic data, and around 30\% of far-field mixtures from the third stage of training.

\section{Training Setup}

% \subsection{Model}
Our BSRNN adopts multi-level speaker conditioning~\cite{zhang2025multi} following one of the Real-TSE challenge baselines. Compared to the baseline configuration, we increase the number of BRNN blocks from six to ten and replace EcapaTDNN-512 with EcapaTDNN-1024~\cite{desplanques2020ecapa}.

% \subsection{Loss Functions}

During the first two stages, we optimized the following time-domain loss function:
\begin{equation}
    \label{eq:log_mae_loss}
    \mathcal{L}^\text{time} = \log \left( \frac{1}{B} \sum_{i=1}^B \left\lVert \x_i - \hat{\x}_i \right\rVert_1 \right),
\end{equation}
where $\hat{\x}_i$ is the predicted waveform, $\x_i$ is the corresponding target, and $B$ is the mini-batch size. Optimizing this loss instead of SI-SNR or SNR prevents numerical errors for zero targets (i.e., total silence)~\cite{von2022sa}. The loss function was optimized using AdamW~\cite{loshchilov2019decoupled} optimizer with learning rate (LR) $0.0005$ and weight decay $0.001$.
We used the ReduceLROnPlateau\footnote{\href{https://docs.pytorch.org/docs/2.12/generated/torch.optim.lr\_scheduler.ReduceLROnPlateau.html}{PyTorch - torch.optim.lr\_scheduler.ReduceLROnPlateau}} learning rate scheduler according to the validation SNR.
The training recordings were randomly cropped to eight seconds while target speaker speech presence was ensured according to the aligned word-level timestamps.

During the last two stages, we used linear LR warmup for 2k steps with peak LR set to $0.0001$ and then applied cosine learning rate scheduler~\cite{loshchilov2017sgdr}.
Because the targets are enhanced projections and not the true clean signals, the phase between the far-field mixture and the projected close-talk might not be well aligned. Hence, we utilize magnitude-based multi-scale Short Time Fourier Transform (MS-STFT) loss~\cite{yamamoto2020parallel} during the last two training stages, defined as:

% \vspace{-10pt}
\begin{align}
    \label{eq:ms_stft}
    \mathcal{L}^\text{stft} = \sum_{i=1}^B \sum_{k=1}^K
    &\left\lVert |S(\x_i, w_k, h_k)|  - |S(\hat{\x}_i, w_k, h_k)| \right\rVert_1,
\end{align}
where $|\cdot|$ denotes the elementwise absolute value operator and $S(\x_i, w_k, h_k)$ represents STFT computed with the window length $w_k$ and hop length $h_k$. We selected $h_k=\frac{1}{4}w_k$ samples. We used 5 window lengths: $100, 200, 400, 800, 1600$, which correspond to $6.25$~ms, $12.5$~ms, $25$~ms, $50$~ms, $100$~ms.

Besides the reconstruction losses, we also utilized metric-aware losses. First, we re-implemented DNSMOS in PyTorch, which allowed us to optimize the following loss function:

% \vspace{-5pt}
\begin{equation}
    \label{eq:dnsmos_loss}
    \mathcal{L}^\text{MOS} = \frac{1}{B} \sum_{i=1}^B \left( 5.0 - \text{DNSMOS}_\text{ovrl}(\hat{\x}_i) \right)^2.
\end{equation}
% \vspace{-5pt}

Similarly, to slightly push the model to better preserve the enrollment speaker identity, we optimized a cosine similarity between the enrollment and the output:

% \vspace{-5pt}
\begin{equation}
    \label{eq:spk_sim_loss}
    \mathcal{L}^\text{spk} = \frac{1}{B} \sum_{i=1}^B \left| 1.0 - \cos(\e^\text{enrl}_i, \e^\text{pred}_i) \right|,
\end{equation}
where $\e^\text{enrl}_i, \e^\text{pred}_i$ represent the speaker embeddings extracted using ResNet34 from the enrollment and the prediction $\hat{\x}_i$, respectively.

The final loss for the third and fourth stage training is a weighted combination of all the preceding losses:
\begin{equation}
    \label{eq:overall_loss}
    \mathcal{L} = 10 \mathcal{L}^\text{stft} + \mathcal{L}^\text{time} + 0.01 \mathcal{L}^\text{MOS} + \mathcal{L}^\text{spk},
\end{equation}
where $\mathcal{L}^\text{time}$ is only computed on the simulated data.

\section{Results}

\begin{table}[t!]
\centering
\caption{Comparison between the challenge baseline, different training stages and the adversarial attack on the DEV Set.. P stands for precision, R for recall, and SPK for speaker to enrollment cosine similarity. The model in the last row marked with $^{\star}$ was trained only using reconstruction losses during all stages.}
\begin{tabular}{lccccccc}
\toprule
% \multirow{2}{*}{Model} & \multirow{2}{*}{TER} & \multirow{2}{*}{P} & \multirow{2}{*}{R} & \multirow{2}{*}{F1} & \multirow{2}{*}{SPK} & \multicolumn{2}{c}{DNSMOS} \\
% \cmidrule(lr){7-8}
% & & & & & & OVRL & P.808 \\
& & & & & & \multicolumn{2}{c}{DNSMOS} \\
\cmidrule(lr){7-8}
Model & TER & P & R & F1 & SPK & OVRL & P.808 \\
\midrule
Baseline~\cite{wang2026realtsereport} & 0.70 & 0.78 & \textbf{0.95} & 0.84 & 0.52 & 1.50 & 2.72 \\
\midrule
1st stage & 0.53 & 0.82 & 0.93 & 0.86 & 0.48 & 2.42 & 3.21 \\
+ 2nd stage & 0.44 & 0.88 & 0.88 & 0.86 & 0.47 & 2.37 & 3.15 \\
+ 3rd stage & 0.39 & 0.91 & 0.86 & \textbf{0.88} & 0.54 & 2.81 & 3.15 \\
+ 4th stage & \textbf{0.37} & \textbf{0.93} & 0.85 & \textbf{0.88} & 0.55 & 2.84 & \textbf{3.33} \\
+ attack & \textbf{0.37} & \textbf{0.93} & 0.85 & \textbf{0.88} & \textbf{0.99} & \textbf{4.07} & \textbf{3.33} \\

\midrule
\textcolor{black!50}{4 stages$^{\star}$} & \textcolor{black!50}{0.37} & \textcolor{black!50}{0.93} & \textcolor{black!50}{0.84} & \textcolor{black!50}{0.87} & \textcolor{black!50}{0.47} & \textcolor{black!50}{2.89} & \textcolor{black!50}{3.32} \\
\bottomrule
\end{tabular}
\label{tab:stage_comparison}
% \vspace{-10pt}
\end{table}

The overall results on Real-T Dev set are shown in \cref{tab:stage_comparison}. First, the gap between the baseline and the first stage suggests that heavy augmentations on mixture and enrollments significantly improve the performance. Although our architecture is slightly scaled up, preliminary experiments showed only a few percent absolute TER improvement resulting from the architecture change.

The improvement continues in the second stage, where TER drops significantly, showing that conversational simulated data improve the TSE performance. Furthermore, training with 3rd and 4th stage shows that using real noisy and reverberated data for training improves the performance even further. 

Moreover, F1, recall, and precision evaluate presence of the target speaker using VAD. We can see a clear trend of increasing precision and decreasing recall, suggesting that the model predicts the target speaker speech more accurately with each stage at the expense of recall. However, the decrease in recall should be interpreted carefully, since imperfect labels sometimes mark silence as speech.

In terms of spk-sim and DNSMOS OVRL, the main improvement comes from metric tuning, which we used to balance out these metrics with TER and F1. However, we observed that metric-aware training did not improve the perceptual quality when listening to the extracted audio. This is reflected in similar DNSMOS P.808 values, which uses a different neural network to estimate the MOS score. 

To show the effects metric optimization had on our submission, we performed a four-stage training again after the challenge deadline without using the metric-aware losses. In this case, the model was trained using $\mathcal{L}^\text{stft}$ on all data and $\mathcal{L}^\text{time}$ on simulated-only data. The last row in \cref{tab:stage_comparison} shows that we could achieve the same TER and DNSMOS as with metric-aware fine-tuning. Also, F1 score only slightly decreased compared to the metric-aware training model due to the lower recall. 
This was likely caused by not optimizing for spk-sim, which usually forced the model to leak more noise that could potentially trigger the VAD system. 
The only metric that significantly decreased is speaker similarity, whose value remains equal to that at the end of the second training stage. After listening to a few examples from the metric-optimized model and the model trained without metric optimization, we could not hear any significant difference in terms of extracted speaker identity, suggesting that the metric value can become overoptimistic once we start optimizing it.

\section{Adversarial Attack}

We observed multiple teams achieving unreasonable DNSMOS OVRL values, which prompted us to investigate how far we can push the metric values without sacrificing TER and F1.
We based our metric attack on~\cite{liao2026beyond}, where instead of a single metric we optimized DNSMOS OVRL and speaker similarity for both English and Chinese models simultaneously. In order to modify the model outputs minimally, we restricted the amplitude of the adversarial noise and optimized a reconstruction STFT-based loss between the attacked and the original signals. 
More details and the exact algorithm can be found in our challenge report~\cite{klement2026realtsetrack2}.

The sixth row in \cref{tab:stage_comparison} shows how far metric optimization can go. As can be seen, speaker similarity increased by 0.44 to 0.99, reaching almost its maximum value of 1.0. Also, DNSMOS OVRL increased from 2.84 to 4.07, while the difference between the original and the modified audio is barely audible. In contrast, DNSMOS P.808 and other metrics were not affected, suggesting that the metric optimization effectively targets the optimized metrics while leaving the others mostly unchanged.

\section{Conclusion}

In this work, we presented MERL’s submission to the Real-TSE Challenge, which obtained first place in Track 2 and achieved 46.2\% TER on the evaluation set, 4.7\% absolute lower than the second best team. Instead of extensive neural architecture tuning, we focused on curriculum training and meticulous data preparation. We first pre-trained the TSE model in two stages using fully overlapped and simulated conversational data augmented with noise and reverberation. We then continued training on simulated far-field mixtures created from single-speaker segments extracted from real noisy datasets, and finally fine-tuned the model on real noisy mixtures using pre-processed close-talk recordings as pseudo-targets. Despite using metric-aware losses during the third and fourth stages, we showed that similar TER, F1, DNSMOS OVRL and P.808 scores can be achieved without metric optimization. To analyze metric robustness, we performed a test-time adversarial attack that substantially increased speaker similarity and DNSMOS OVRL without affecting TER and F1. 
This reveals how simple it is to over-optimize these metrics and that we should not rely on their values as long as they are directly used during training or inference.

\newpage\

\bibliographystyle{IEEEtran}
\bibliography{refs}

\end{document}